\documentclass[aps,prl,reprint,superscriptaddress,amsmath,amssymb,floatfix]{revtex4-2}
\usepackage{graphicx}
\usepackage{bm}
\usepackage{microtype}
\usepackage{hyperref}
\hypersetup{colorlinks=true,citecolor=blue,linkcolor=blue,urlcolor=blue}

\begin{document}

\title{Radial Instability in QCD Axion Quasibreathers}
\author{Luca Visinelli}
\email{lvisinelli@unisa.it \newline }
\affiliation{Dipartimento di Fisica ``E. R. Caianiello'', Universit\`a degli Studi di Salerno, Via Giovanni Paolo II 132, 84084 Fisciano (SA), Italy}
\affiliation{Istituto Nazionale di Fisica Nucleare, Gruppo Collegato di Salerno, Sezione di Napoli, Via Giovanni Paolo II 132, 84084 Fisciano (SA), Italy}
\date{\today}

\begin{abstract}
The lifetime of localized axion configurations depends on both their radiative losses and their stability against perturbations. In three spatial dimensions, attractive self-interactions give rise to a radial instability in the small-amplitude limit. Here we investigate how this instability governs the nonlinear evolution of quasibreathers in the full chiral QCD axion potential. Using an outgoing Floquet analysis, we recover the growth rate and fundamental radial mode of the unstable nonrelativistic axion star branch in the weak binding limit. At central fundamental amplitude $\theta_{\rm core}=2$, the growth rate exceeds the cubic Schr\"odinger prediction by $28.6\%$. Reducing the initial perturbation amplitude from $|\delta|=10^{-3}$ to $3\times10^{-4}$ delays half-core depletion by $37.36\,m_a^{-1}$ and $37.46\,m_a^{-1}$ for positive and negative perturbations, respectively, in agreement with the Floquet prediction of $37.39\,m_a^{-1}$. By projecting the quasibreather residual onto the adjoint Floquet mode, we also predict the shift in depletion time under controlled refinement of the background grid.
\end{abstract}

\maketitle

\emph{\textbf{Introduction.---}}
The QCD axion, introduced as a solution to the strong $CP$ problem, is also a well-motivated dark matter candidate~\cite{Peccei:1977hh, Weinberg:1977ma, Wilczek:1977pj, Preskill:1982cy, Abbott:1982af, Dine:1982ah, DiLuzio:2020wdo}. Coherent axion fields can form self-gravitating condensates and localized configurations where nonlinear self-interactions become important~\cite{Kaup:1968zz, Ruffini:1969qy, Seidel:1991zh, Tkachev:1991ka, Kolb:1993hw, Barranco:2010ib, Visinelli:2021uve, Yin:2024xov}. Dilute axion stars arise from the balance of gravity and gradient pressure, with attractive self-interactions setting a maximum mass at which stability changes~\cite{Chavanis:2011zm, Chavanis:2016dab, Schiappacasse:2017ham, Hertzberg:2018zte}.

At larger central amplitudes, nonrelativistic treatments have identified an unstable intermediate branch and suggested the existence of dense configurations~\cite{Chavanis:2017loo, Eby:2019ntd}. In our earlier work~\cite{Visinelli:2017ooc}, we showed that the single harmonic approximation breaks down in the dense regime, where nonlinear axion configurations behave as radiating pseudobreathers rather than stationary stars. A quantitative comparison of the radial eigenmodes obtained in the nonrelativistic description and in the relativistic multiharmonic chiral theory provides a means of assessing the correspondence between these configurations.

The nonlinear fate of axion stars has been explored primarily through gravitational collapse. Attractive interactions can drive a dilute star toward a concentrated core, followed by relativistic axion emission in a bosenova event~\cite{Levkov:2016rkk, Michel:2018nzt}. Fully relativistic simulations have identified regimes of black hole formation, dispersal, and long-lived oscillations~\cite{Helfer:2016ljl}. Localized axion configurations can also form without gravity, when self-resonance fragments an oscillating field in a potential shallower than quadratic~\cite{Zhang:2025pgb}. A different question concerns the evolution of an already localized nonlinear configuration, whose scalar radiation may be extremely weak even without gravitational support. Oscillon and quasibreather studies have examined radiative losses, Floquet instabilities, and nonlinear evolution~\cite{Copeland:1995fq, Fodor:2006zs, Amin:2010jq, Eby:2018dat, Zhang:2020bec, Cyncynates:2021rtf, Levkov:2022egq}, while variational analyses provide stability criteria within restricted families~\cite{Kusmartsev:2026cea}. In particular, Ref.~\cite{Cyncynates:2021rtf} developed a quasibreather framework with radiative boundary conditions and a Floquet stability analysis, investigating oscillon evolution in the chiral QCD axion potential. Weak scalar radiation alone does not guarantee longevity, since an unstable radial mode can drive the field away from its initial profile on a much shorter timescale.

\begin{figure}[tbh]
	\centering
	\includegraphics[width=\linewidth]{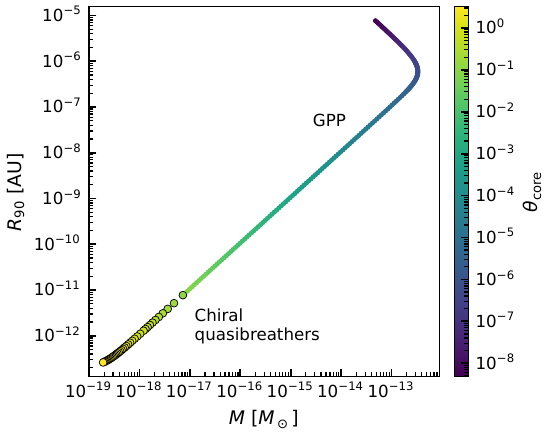}
	\caption{Mass and radius of QCD axion configurations for $f_a=10^{11}\,\mathrm{GeV}$ and $m_a=57\,\mu\mathrm{eV}$. Colors give the central fundamental field amplitude $\theta_{\rm core}$. Small dots show the self-gravitating GPP sequence discussed in Ref.~\cite{Visinelli:2017ooc}, while outlined points give multiharmonic chiral quasibreathers. For the GPP solutions, $M$ is the nonrelativistic rest mass, while for quasibreathers it is the field energy averaged over an oscillation cycle inside $x=8/\sqrt{1-\omega^2}$. The radius $R_{90}$ encloses $90\%$ of the corresponding mass or energy. The dilute and nonlinear configurations are obtained in different dynamical approximations.}
	\label{fig:mass_radius}
\end{figure}

In this {\it Letter}, we quantify the radial instability of chiral QCD axion quasibreathers and investigate its predictive power for nonlinear evolution. We compare independently calculated gravitational, nonrelativistic, and outgoing relativistic unstable modes, establishing quantitative agreement in their common regime of validity and determining departures from the cubic Schr\"odinger scaling at larger field amplitudes. We then test whether the Floquet growth rate predicts the onset of nonlinear departure, core depletion, and outward energy transport. Finally, by projecting the background evolution residual onto the adjoint Floquet mode, we determine the effective excitation of the instability in the absence of an explicitly injected perturbation and test how the onset changes under refinement of the background grid. We work in units $\hbar=c=1$.

\emph{\textbf{Nonlinear axion configurations.---}} We describe the dimensionless QCD axion field $\theta=a/f_a$ by the zero-temperature chiral potential~\cite{Crewther:1979pi, DiVecchia:1980yfw, GrilliDiCortona:2015jxo}
\begin{equation}
	V(a)=m_a^2f_a^2 U(\theta),\qquad U(\theta)=\frac{1-\sqrt{1-4c_z\sin^2(\theta/2)}}{c_z}\,,
	\label{eq:potential}
\end{equation}
where $c_z=z/(1+z)^2\simeq0.22$, $z=m_u/m_d\simeq0.48$, and $U''(0)=1$. Using $\tau=m_at$ and $x=m_ar$, the spherically symmetric field equation in flat spacetime is
\begin{equation}
    \partial_\tau^2\theta-\frac{1}{x^2}\partial_x(x^2\partial_x\theta)+U'(\theta)=0\,.
    \label{eq:kg}
\end{equation}
At fixed $\theta_{\rm core}$ and $z$, the dimensionless growth rates in flat spacetime are independent of $f_a$ and $m_a$, with the physical growth rate given by $m_a\gamma$. For the nonlinear quasibreathers considered below, the gravitational potential is much smaller than the frequency detuning $1-\omega$, allowing gravity to be neglected in their local evolution. For $\theta_{\rm core}=2$, the gravitational potential associated with the enclosed core mass reaches $1\%$ of this detuning only at $f_a\simeq7.5\times10^{15}\,\mathrm{GeV}$, as estimated in Supplemental Material Sec.~\ref{app:ekg}. Near the critical point of dilute axion stars, however, gravity is essential, as it competes with gradient pressure and attractive self-interactions.

We construct localized oscillating profiles from the fundamental mode and its odd harmonics,
\begin{equation}
	\bar\theta(\tau,x)=\sum_{n\,{\rm odd}}\big[c_n(x)\cos(n\omega\tau)+d_n(x)\sin(n\omega\tau)\big]\,,
	\label{eq:background}
\end{equation}
where $\omega<1$ is the fundamental frequency in units of $m_a$. We set $d_1(x)=0$ in the projected harmonic system and define $\theta_{\rm core}=c_1(0)$. The profiles are obtained by projecting Eq.~\eqref{eq:kg} onto a finite set of odd harmonics, imposing regularity at the origin, localization of the fundamental component, and outgoing boundary conditions for harmonics with $n\omega>1$. Since a radiating configuration cannot be an exactly periodic solution of an isolated real scalar field, we use quasibreather for this approximately periodic background. The resulting field and its time derivative provide the initial data for the nonlinear evolution of Eq.~\eqref{eq:kg}. The numerical calculations are performed using \texttt{DASQ} (Dense Axion Star Quasibreathers), developed for this work. As an independent cross-check in the strongly bound regime, we recover the suppression of scalar radiation near $\omega\simeq0.6$ reported in Ref.~\cite{Cyncynates:2021rtf}, as discussed in Supplemental Material Sec.~\ref{app:ekg}. Details of the quasibreather construction and nonlinear evolution considered here are given in the Supplemental Material. In our earlier work~\cite{Visinelli:2017ooc}, the mass--radius relation obtained within the single harmonic approximation shows a second turning point, suggesting the existence of a dense branch beyond the unstable intermediate branch. The multiharmonic quasibreathers constructed here have no second turning point within the near-threshold regime investigated.

Figure~\ref{fig:mass_radius} illustrates the mass--radius relation from dilute self-gravitating stars to strongly nonlinear localized cores, with the central field amplitude indicated by color. The quasibreather configurations span $0.1\leq\theta_{\rm core}\leq3.2$, with $0.9909\lesssim\omega<1$, and probe the nonlinear chiral potential despite remaining weakly bound. The dilute and critical sequences follow from the nonrelativistic Gross--Pitaevskii--Poisson (GPP) description, while the relativistic configurations include the full chiral potential and radiating harmonics. Recent comparisons of nonrelativistic and general relativistic axion star solutions have quantified the importance of relativistic corrections at stronger binding~\cite{Arabameri:2026qgc}. The mass--radius relation alone, however, does not determine dynamical stability. To investigate the response to radial perturbations, we examine the homogeneous variational equation about the prescribed quasibreather background, $\theta=\bar\theta+\eta$,
\begin{equation}
    \left[\partial_\tau^2-\nabla_x^2+U''(\bar\theta)\right]\eta=0\,.
    \label{eq:linear}
\end{equation}
Because the background is only approximately periodic, its residual in the full Klein--Gordon equation is assessed separately from the homogeneous instability spectrum. We seek Floquet perturbations of the form $\eta=e^{s\tau}p(\tau,x)$, where $p$ is periodic in time and $\gamma={\rm Re}\,s$ determines the dimensionless growth rate. The coupled radial sideband equations are solved with analytic outgoing boundary conditions to avoid artificial reflections, as detailed in Supplemental Material Sec.~\ref{app:modes}. A positive radial growth rate establishes instability within the examined sector without requiring a complete determination of the Floquet spectrum.

\begin{figure}[tbp]
    \centering
    \includegraphics[width=\linewidth]{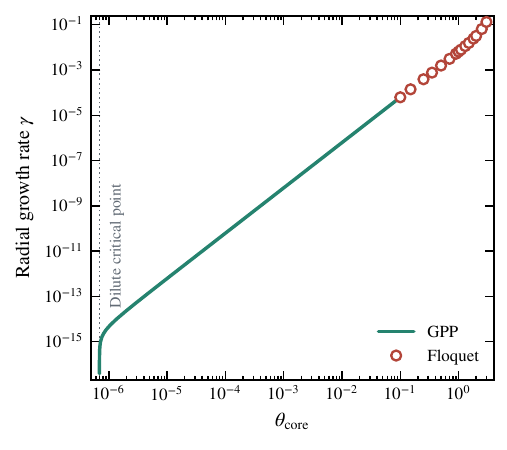}
	\caption{Radial instability growth rate $\gamma$ as a function of the central field amplitude $\theta_{\rm core}$. The solid curve shows the self-gravitating GPP result, while open circles denote the outgoing Floquet modes of the chiral quasibreathers. The dotted vertical line marks the critical point of the dilute axion star sequence.}
	\label{fig:instability}
\end{figure}

Figure~\ref{fig:instability} shows the radial instability growth rate across the sampled configurations. A positive radial Floquet exponent is found for all examined amplitudes in $0.1\leq\theta_{\rm core}\leq3.0$. This interval samples the weak binding branch and its continuation toward larger field amplitudes, but does not extend to the strongly bound configurations near the minimum of radiative power. We consider two representative quasibreathers with $\theta_{\rm core}=2$ and $1$, whose fundamental frequencies are $\omega\simeq0.995647$ and $0.998869$, respectively. The corresponding outgoing Floquet growth rates are $\gamma=0.0322045$ and $0.0065264$, giving instability timescales $\tau_{\rm inst}=\gamma^{-1}\simeq31$ and $153$. For $\theta_{\rm core}=2$, the outgoing Floquet calculation is independently checked by evolving the linearized field over one background period, yielding a relative difference of $2\times10^{-7}$ on the same background. The growing mode is localized in the nonlinear core.

We perturb both the field and its time derivative along the unstable Floquet mode, using either sign and a controlled amplitude $|\delta|$. We fix the overall sign by requiring $\eta(0,0)>0$, so that $\delta>0$ raises the central field in both benchmarks. For $\theta_{\rm core}=2$ and $|\delta|=3\times10^{-4}$, projecting the difference between trajectories of opposite sign onto the adjoint mode gives a growth rate of $0.032207$ over $25\leq\tau\leq75$, consistent with the outgoing Floquet value. Exponential amplification predicts a logarithmic dependence of the departure time on the perturbation amplitude, $\tau_{\rm dep}=A_\pm+\gamma^{-1}\ln(1/|\delta|)$, where $A_\pm$ depends on the perturbation sign and departure criterion~\cite{Honda:2001xg}. We test this prediction by comparing the times at which trajectories with the same perturbation sign cross a fixed energy threshold.

\emph{\textbf{Connection to the weak binding instability.---}} The radial instability can be understood analytically in the weak binding limit, where the dynamics allows a nonrelativistic description. Writing $\theta\simeq[\psi e^{-i\tau}+\psi^*e^{i\tau}]/\sqrt{2}$ and expanding the chiral potential gives the attractive quartic coupling $\lambda_4=-1+3c_z<0$. At leading order, the complex envelope obeys the GPP equations,
\begin{equation}
    i\partial_\tau\psi=\left[-\frac12\nabla_x^2+\Phi_N+\frac{\lambda_4}{8}|\psi|^2\right]\psi\,,\quad \nabla_x^2\Phi_N=4\pi\beta|\psi|^2\,,
    \label{eq:gpp}
\end{equation}
where $\beta=Gf_a^2$. Perturbations of the gravitational potential $\Phi_N$ are essential for determining radial stability near the maximum mass $M_{\rm crit}$ of the dilute axion star sequence. At this turning point, the radial mode becomes marginal, marking the transition between stable and unstable configurations. For $f_a=10^{11}\,\mathrm{GeV}$, the critical central amplitude is $\theta_{\rm core}\equiv\sqrt{2}|\psi(0)|\simeq6.91\times10^{-7}$, marked by the dotted line in Fig.~\ref{fig:instability}.

At larger but still sufficiently small field amplitudes, attractive self-interactions dominate gravity and the dynamics approaches the cubic nonlinear Schr\"odinger (NLS) limit. In $1+1$ dimensions, the nonrelativistic Floquet modes of small-amplitude quasibreathers are independent of the potential at leading order, with discrete modes associated only with translations, boosts, and amplitude changes~\cite{Evslin:2025qgc}. In three spatial dimensions, the ground state instead has the unstable slope of the Vakhitov--Kolokolov criterion~\cite{Vakhitov:1973lcn}. The existence of this instability is expected from the nonrelativistic theory. Our calculation quantifies its continuation into the relativistic quasibreather description. The radial growth rate scales as $\gamma\simeq C_{\rm NLS}\theta_{\rm core}^2$, where $C_{\rm NLS}\simeq0.00626$ for $z=0.48$ is obtained independently from the nonrelativistic radial stability problem. At $\theta_{\rm core}=0.1$, the outgoing chiral Floquet rate exceeds the cubic prediction by a fraction $3.62\times10^{-4}$, while the normalized overlap of the reconstructed nonrelativistic mode and the Floquet fundamental differs from unity by less than $10^{-5}$. The agreement in both eigenvalues and eigenfunctions identifies the same unstable radial direction in the common regime of validity of the two descriptions.

For $z=0.48$, the leading departures from the cubic NLS prediction are well described by
\begin{equation}
    \gamma\simeq C_{\rm NLS}\theta_{\rm core}^2\left(1+0.0359\,\theta_{\rm core}^2+0.0068\,\theta_{\rm core}^4\right)\,.
    \label{eq:weak_fit}
\end{equation}
This empirical expression reproduces the outgoing Floquet growth rates to within $0.01\%$ at all sampled amplitudes in the interval $0.1\leq\theta_{\rm core}\leq1$. At larger amplitudes, deviations from the cubic scaling become more pronounced. For $\theta_{\rm core}=2$, the ratio $\gamma/\theta_{\rm core}^2$ exceeds $C_{\rm NLS}$ by $28.6\%$, reflecting the combined effects of higher-order self-interactions and relativistic corrections.

These results establish a quantitative connection between the radial instability emerging at the dilute critical point and that of the sampled nonlinear quasibreathers through their common self-interaction-dominated nonrelativistic limit. They do not constitute a fully relativistic continuation of the self-gravitating sequence. Nonlinear evolution in the cubic Schr\"odinger limit at $\theta_{\rm core}=0.1$ further reproduces the predicted logarithmic dependence of the onset time on the initial perturbation amplitude, with opposite perturbation signs leading to spreading and focusing. Details are given in Supplemental Material Secs.~\ref{app:modes} and~\ref{app:nonlinear}.

\begin{figure*}[t]
	\centering
	\includegraphics[width=\textwidth]{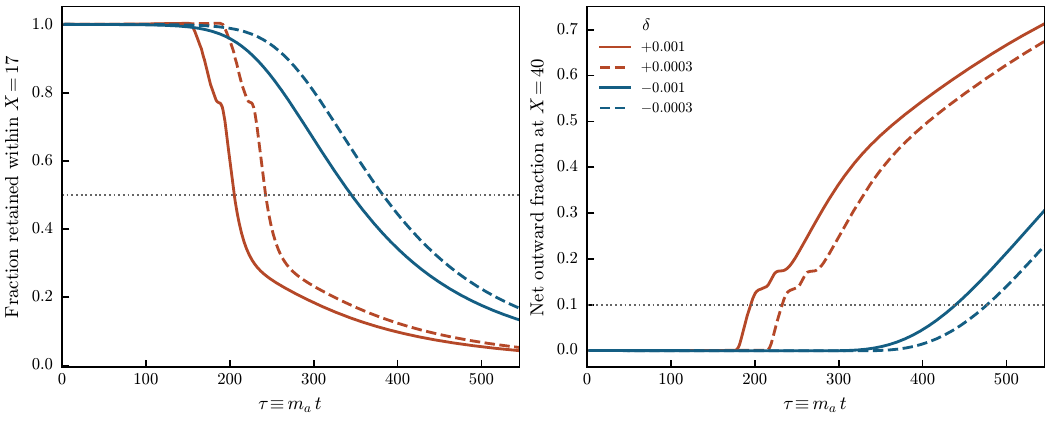}
    \caption{Core depletion and outward energy transport for $\theta_{\rm core}=2$. The left panel shows the cycle-averaged energy within the fixed radius $X = 17.0 \simeq X_{90}$, normalized to the initial enclosed energy of each trajectory. The right panel shows the cycle-averaged net outward energy fraction $F_{40}$ through $X=40$. Solid and dashed curves correspond to $|\delta|=10^{-3}$ and $3\times10^{-4}$, respectively. Positive (red) and negative (blue) perturbations initially raise and lower the central field, respectively. Dotted lines mark half-core depletion and $10\%$ net outflow. Trajectories use the grid spacing $h=0.05$.}
    \label{fig:transport}
\end{figure*}

\emph{\textbf{Core depletion and outward energy transport.---}}
We compare the instability timescale with the timescale for energy loss through scalar radiation. For an exact solution of Eq.~\eqref{eq:kg}, the energy $\mathcal E_X$ enclosed within a sphere of dimensionless radius $X$ and the outward power $\mathcal P_X$ satisfy
\begin{align}
    \mathcal E_X(\tau)&=4\pi\int_0^X {\rm d}x\,x^2 \left[\frac{\theta_\tau^2+\theta_x^2}{2}+U(\theta)\right]\,, \nonumber\\
    \mathcal P_X(\tau)&=-4\pi X^2\theta_\tau\theta_x\big|_X, \qquad \frac{{\rm d}\mathcal E_X}{{\rm d}\tau}=-\mathcal P_X\,.
    \label{eq:energy}
\end{align}
The corresponding physical energy is $(f_a^2/m_a)\mathcal E_X$. For $\theta_{\rm core}=2$, the outgoing harmonics of the quasibreather carry a dimensionless power $\langle\mathcal P_{\rm out}\rangle\simeq3\times10^{-8}$ once averaged over a cycle, while the average energy inside $X=30$ is $\langle\mathcal E_{30}\rangle\simeq2.2\times10^3$. Assuming a fixed quasibreather profile, we estimate the radiation timescale as
\begin{equation}
    \tau_{\rm rad}\equiv\frac{\langle\mathcal E_{30}\rangle}{\langle\mathcal P_{\rm out}\rangle}\simeq7.2\times10^{10}\,,
    \label{eq:leakage}
\end{equation}
so that the ratio between the nominal radiation timescale and the linear instability timescale is $\gamma\tau_{\rm rad}\simeq2.3\times10^9$. This hierarchy compares two properties of the initial quasibreather rather than two independently determined physical lifetimes. In particular, $\tau_{\rm rad}$ assumes that the initial profile and its radiative power remain unchanged, whereas $\tau_{\rm inst}$ characterizes the exponential amplification of an unstable perturbation. The actual departure time additionally depends on the initial excitation of the unstable mode. Once nonlinear departure occurs, the field profile and its radiative properties evolve, invalidating the frozen-profile estimate.

We characterize the nonlinear energy redistribution using the initial core radius $X_{90}$, defined separately for each configuration as the radius enclosing $90\%$ of the initial reference energy including the exponentially decaying tail. We obtain $X_{90}\simeq17.0$ and $33.5$ for $\theta_{\rm core}=2$ and $1$, respectively, and normalize the core energy of each trajectory to its own initial value. To quantify outward transport, we introduce the signed cumulative energy fraction $F_X(\tau)=\int_0^\tau\mathcal P_X(\tau')\,{\rm d}\tau'/\mathcal E_X(0)$, where the denominator is the initial enclosed energy of each trajectory. The Floquet growth rate predicts that reducing the initial perturbation from $|\delta|=10^{-3}$ to $3\times10^{-4}$ delays the crossing of a fixed nonlinear threshold by $\Delta\tau=\gamma^{-1}\ln(10/3)$. For $\theta_{\rm core}=2$, this gives $\Delta\tau\simeq37.4$.

Figure~\ref{fig:transport} shows the depletion of the localized core and the outward energy transport for $\theta_{\rm core}=2$. Reducing the initial perturbation amplitude from $|\delta|=10^{-3}$ to $3\times10^{-4}$ delays half-core depletion by $37.4$ and $37.5$ for positive and negative perturbations, respectively, compared with the Floquet prediction $\Delta\tau\simeq37.4$. The corresponding delays in reaching $10\%$ cycle-averaged net outward energy transport through $X=40$ are $37.5$ for both perturbation signs. The same logarithmic dependence is recovered at $\theta_{\rm core}=1$, where the outgoing Floquet growth rate is $\gamma\simeq6.5\times10^{-3}$. The loss of $10\%$ of the initial core energy is delayed by $185.1$ and $184.6$ for positive and negative perturbations, respectively, compared with the predicted delay of $184.5$. For positive perturbations, the $10\%$ outward transport threshold through $X=85$ gives a delay of $187.6$, while neither negative perturbation reaches this threshold by $\tau=1500$. The independently determined Floquet exponent thus predicts the shifts in the resolved energy thresholds to within $2\%$ for both benchmarks. The subsequent redistribution of energy depends on the perturbation direction, with initially enhanced central amplitudes leading to more rapid outward energy transport.

The core depletion histories in Fig.~\ref{fig:transport} are evaluated within the fixed grid radius $X=17.0 \simeq X_{90}$ and normalized to the initial enclosed energy of each trajectory. For $\theta_{\rm core}=2$, halving the spatial and temporal evolution steps changes the four seeded half-depletion times by less than $4\times10^{-3}$, whereas the corresponding time for the unperturbed trajectory shifts from $653.7$ to $635.4$. The sensitivity of the latter reflects the excitation of the unstable mode by residual contributions associated with the preparation and numerical evolution of the quasibreather. Consequently, the departure time of the unperturbed configuration cannot be interpreted as an intrinsic lifetime. Numerical details and convergence tests for both benchmarks are provided in Supplemental Material Sec.~\ref{app:nonlinear}. To investigate the origin of this sensitivity, we next examine the projection of the quasibreather residual onto the adjoint Floquet mode.

\emph{\textbf{Excitation of the unstable mode.---}} The quasibreather provides an approximately periodic background rather than an exact solution of the nonlinear evolution equations. Consequently, even in the absence of an explicitly injected perturbation, its evolution residual can excite the unstable radial mode. To quantify this effect, we consider the discretized phase-space vector $\bm Y=(x\theta,x\theta_\tau)$, the prepared periodic background $\overline{\bm Y}(\tau)$, and the evolution residual
\begin{equation}
    \bm f(\tau)=\bm F_h[\overline{\bm Y}(\tau)]-\partial_\tau\overline{\bm Y}(\tau)\,,
    \label{eq:main_residual}
\end{equation}
where $\bm F_h$ is the discretized Klein--Gordon evolution operator. Let $\bm M$ be the monodromy matrix of the linearized evolution over one background period $T$, and let $\bm\ell$ be its unstable left eigenvector, normalized by $\bm\ell^{\rm T}\bm q=1$ for the injected perturbation vector $\bm q$. The corresponding Floquet multiplier is $\mu=e^{\gamma T}$. Projecting the linearized forced evolution onto the adjoint mode gives the stroboscopic recurrence
\begin{equation}
    A_{j+1}=\mu A_j+B\,,
    \label{eq:main_recurrence}
\end{equation}
where $A_j$ is the amplitude of the unstable mode after $j$ background periods, and $B$ is the projection onto the adjoint mode of the response to the residual over one period. For an initial perturbation $A_0=\delta$, the solution yields
\begin{equation}
    A_j=(\delta+\delta_{\rm eff})\mu^j-\delta_{\rm eff}\,,\qquad \delta_{\rm eff}=\frac{B}{\mu-1}\,.
    \label{eq:main_seed}
\end{equation}
The amplitude of the growing contribution is set by the combination $\delta+\delta_{\rm eff}$. When this mode dominates the evolution, the time required to reach a given departure threshold scales as
\begin{equation}
    \tau_{\rm dep}\simeq A_\pm+\gamma^{-1}\ln\frac{1}{|\delta+\delta_{\rm eff}|}\,.
    \label{eq:main_onset}
\end{equation}

To isolate the contribution of background discretization errors, we construct a separate sequence of $\theta_{\rm core}=2$ quasibreathers using a second-order background solver, instead of the fourth-order method used for the main results. At fixed radius $X_{\rm b}=60$ and fixed evolution grid, the magnitude of the effective seed $|\delta_{\rm eff}|$ decreases approximately fourfold with each halving of the background grid spacing. In the absence of an injected perturbation $\delta=0$, two successive preparations with the same seed sign are predicted to differ in their departure times by
\begin{equation}
    \Delta\tau=\gamma^{-1}\ln\left|\frac{\delta_{\rm eff}^{\rm coarse}}{\delta_{\rm eff}^{\rm fine}}\right|\,.
    \label{eq:main_refinement}
\end{equation}
The predicted delays for three successive refinements are $43.0$, $42.8$, and $42.0$, compared with measured half-core depletion delays of $42.5$, $42.5$, and $42.0$, respectively. The effective seed is obtained independently from the background residual, without fitting the nonlinear evolution. For the fourth-order background used in Fig.~\ref{fig:transport}, halving the evolution grid spacing advances half-core depletion by $18.3$, compared with the prediction of $20.4$ from the spatially discretized residual. Including time integration errors through the projection of the first period of the nonlinear evolution gives an advance of $18.2$. At the finer resolution, approximately $97\%$ of the net projected seed comes from the region where the radiative harmonics are smoothly suppressed. The effective seed thus depends on both the preparation and numerical evolution of the quasibreather. Further details are given in Supplemental Material Sec.~\ref{app:residual}.

\emph{\textbf{Discussion and conclusions.---}} The radial instability of weakly bound oscillons in three spatial dimensions is an established consequence of attractive nonlinear dynamics. In this work, we have quantified the connection between the radial instability emerging at the critical mass of dilute axion stars and the outgoing relativistic Floquet mode of chiral QCD axion quasibreathers. At $\theta_{\rm core}=0.1$, the relativistic growth rate exceeds the cubic prediction by a fraction $3.6\times10^{-4}$, while the normalized fundamental mode overlap differs from unity by less than $10^{-5}$. At $\theta_{\rm core}=2$, the relativistic chiral growth rate exceeds the cubic Schr\"odinger prediction by $28.6\%$.

The Floquet exponent predicts the logarithmic shifts in core depletion and outward energy transport to within $2\%$ for the benchmarks considered. In the absence of an injected perturbation, projecting the background residual onto the adjoint Floquet mode predicts the delay in core depletion to within $1.2\%$ in a controlled sequence of second-order background preparations. For the fourth-order backgrounds, time integration errors also contribute appreciably to the excitation of the unstable mode. When contributions to the effective seed nearly cancel, both its sign and the expected direction of departure become sensitive to the preparation of the quasibreather.

For $\theta_{\rm core}=2$, the nominal radiation timescale exceeds the linear instability timescale by approximately nine orders of magnitude. Neither timescale alone, however, determines the longevity of the configuration. The onset of nonlinear departure depends on the excitation of the unstable mode, while the subsequent evolution depends on the perturbation direction and nonlinear energy redistribution. Our analysis is restricted to radial perturbations. Since different angular momentum sectors decouple at linear order on a spherical background, nonradial modes may introduce additional instabilities but cannot remove the radial instability identified here. Our results for weakly bound and intermediate-amplitude configurations neither exclude a stable branch at stronger binding nor establish complete dispersal of the depleted core. Extending the outgoing Floquet analysis to strongly bound configurations and determining their nonlinear fate remain open questions.

\begin{acknowledgments}
This work is supported by the Istituto Nazionale di Fisica Nucleare (INFN) through the Commissione Scientifica Nazionale 4 Iniziativa Specifica ``Quantum Universe'' (QGSKY), and Commissione Scientifica Nazionale 2 through QUAX and Einstein Telescope. The author used OpenAI's ChatGPT Astra 6.3 and Anthropic's Claude Opus 5.6 to assist in code development, numerical analysis, and drafting parts of the manuscript. The author reviewed all material and takes full responsibility for the results and conclusions presented in this work.
\end{acknowledgments}

\emph{\textbf{Data availability.---}} The numerical code developed for this work, \texttt{DASQ} (Dense Axion Star Quasibreathers), together with the numerical data supporting the findings of this study, is publicly available on Zenodo~\cite{visinelli_2026_24623386}.

\bibliographystyle{apsrev4-1}
\bibliography{references}

@article{Barkley_Henderson_1996,
	author = {Barkley, Dwight and Henderson, Ronald D.},
	doi = {10.1017/S0022112096002777},
	journal = {Journal of Fluid Mechanics},
	pages = {215--241},
	title = {Three-dimensional Floquet stability analysis of the wake of a circular cylinder},
	volume = {322},
	year = {1996}}

@article{Yin:2024xov,
    author = "Yin, Ziwen and Visinelli, Luca",
    title = "{Axion star condensation around primordial black holes and microlensing limits}",
    eprint = "2404.10340",
    archivePrefix = "arXiv",
    primaryClass = "hep-ph",
    reportNumber = "CA21106; CA21136",
    doi = "10.1088/1475-7516/2024/10/013",
    journal = "JCAP",
    volume = "10",
    pages = "013",
    year = "2024"
}

@article{Arabameri:2026qgc,
    author = "Arabameri, Parisa and Arias, Paola and Colip{\'\i}-Marchant, Francisco and Schiappacasse, Enrico D.",
    title = "{A Unified Numerical Study of Axion Stars: From the Nonrelativistic Regime to General Relativity}",
    eprint = "2609.13638",
    archivePrefix = "arXiv",
    primaryClass = "hep-ph",
    month = "9",
    year = "2026"
}

@article{Chavanis:2017loo,
	archiveprefix = {arXiv},
	author = {Chavanis, Pierre-Henri},
	doi = {10.1103/PhysRevD.98.023009},
	eprint = {1710.06268},
	journal = {Phys. Rev. D},
	number = {2},
	pages = {023009},
	primaryclass = {gr-qc},
	title = {{Phase transitions between dilute and dense axion stars}},
	volume = {98},
	year = {2018}}

@article{GrillidiCortona:2015jxo,
	archiveprefix = {arXiv},
	author = {Grilli di Cortona, Giovanni and Hardy, Edward and Pardo Vega, Javier and Villadoro, Giovanni},
	doi = {10.1007/JHEP01(2016)034},
	eprint = {1511.02867},
	journal = {JHEP},
	pages = {034},
	primaryclass = {hep-ph},
	title = {{The QCD axion, precisely}},
	volume = {01},
	year = {2016}}

@article{Crewther:1979pi,
	author = {Crewther, R. J. and Di Vecchia, P. and Veneziano, G. and Witten, Edward},
	doi = {10.1016/0370-2693(79)90128-X},
	journal = {Phys. Lett. B},
	note = {[Erratum: Phys.Lett.B 91, 487 (1980)]},
	pages = {123},
	reportnumber = {CERN-TH-2735},
	title = {{Chiral Estimate of the Electric Dipole Moment of the Neutron in Quantum Chromodynamics}},
	volume = {88},
	year = {1979}}

@article{Barranco:2010ib,
	archiveprefix = {arXiv},
	author = {Barranco, J. and Bernal, A.},
	doi = {10.1103/PhysRevD.83.043525},
	eprint = {1001.1769},
	journal = {Phys. Rev. D},
	pages = {043525},
	primaryclass = {astro-ph.CO},
	title = {Self-gravitating system made of axions},
	volume = {83},
	year = {2011}}

@article{Chavanis:2011zm,
	archiveprefix = {arXiv},
	author = {Chavanis, Pierre-Henri and Delfini, Luca},
	doi = {10.1103/PhysRevD.84.043532},
	eprint = {1103.2054},
	journal = {Phys. Rev. D},
	pages = {043532},
	primaryclass = {astro-ph.CO},
	title = {Mass-radius relation of Newtonian self-gravitating Bose-Einstein condensates with short-range interactions: II. Numerical results},
	volume = {84},
	year = {2011}}

@misc{visinelli_2026_24623386,
  author = {Visinelli, Luca},
  title  = {{DASQ}: Dense Axion Star Quasibreathers},
  year   = {2026},
  month  = nov,
  doi    = {10.5281/zenodo.24623386},
  note   = {Zenodo, \url{https://doi.org/10.5281/zenodo.24623386}}
}

@article{DiVecchia:1980yfw,
    author = "Di Vecchia, P. and Veneziano, G.",
    title = "{Chiral Dynamics in the Large n Limit}",
    reportNumber = "CERN-TH-2814",
    doi = "10.1016/0550-3213(80)90370-3",
    journal = "Nucl. Phys. B",
    volume = "171",
    pages = "253--272",
    year = "1980"
}

@article{DiLuzio:2020wdo,
    author = "Di Luzio, Luca and Giannotti, Maurizio and Nardi, Enrico and Visinelli, Luca",
    title = "{The landscape of QCD axion models}",
    eprint = "2003.01100",
    archivePrefix = "arXiv",
    primaryClass = "hep-ph",
    reportNumber = "DESY 20-036, DESY-20-036",
    doi = "10.1016/j.physrep.2020.06.002",
    journal = "Phys. Rept.",
    volume = "870",
    pages = "1--117",
    year = "2020"
}

@article{Chavanis:2016dab,
    author = "Chavanis, Pierre-Henri",
    title = "{Collapse of a self-gravitating Bose-Einstein condensate with attractive self-interaction}",
    eprint = "1604.05904",
    archivePrefix = "arXiv",
    primaryClass = "astro-ph.CO",
    doi = "10.1103/PhysRevD.94.083007",
    journal = "Phys. Rev. D",
    volume = "94",
    number = "8",
    pages = "083007",
    year = "2016"
}

@article{Kolb:1993hw,
    author = "Kolb, Edward W. and Tkachev, Igor I.",
    title = "{Nonlinear Axion Dynamics and Formation of Cosmological Pseudo-Solitons}",
    eprint = "astro-ph/9311037",
    archivePrefix = "arXiv",
    reportNumber = "FERMILAB-PUB-93-335-A",
    doi = "10.1103/PhysRevD.49.5040",
    journal = "Phys. Rev. D",
    volume = "49",
    pages = "5040--5051",
    year = "1994"
}

@article{Vakhitov:1973lcn,
    author = "Vakhitov, N. G. and Kolokolov, A. A.",
    title = "{Stationary solutions of the wave equation in a medium with nonlinearity saturation}",
    doi = "10.1007/BF01031343",
    journal = "Radiophys. Quant. Electron.",
    volume = "16",
    number = "7",
    pages = "783--789",
    year = "1973"
}

@article{Schiappacasse:2017ham,
    author = "Schiappacasse, Enrico D. and Hertzberg, Mark P.",
    title = "{Analysis of Dark Matter Axion Clumps with Spherical Symmetry}",
    eprint = "1710.04729",
    archivePrefix = "arXiv",
    primaryClass = "hep-ph",
    doi = "10.1088/1475-7516/2018/01/037",
    journal = "JCAP",
    volume = "01",
    pages = "037",
    year = "2018",
    note = "[Erratum: JCAP 03, E01 (2018)]"
}

@article{Visinelli:2017ooc,
	archiveprefix = {arXiv},
	author = {Visinelli, Luca and Baum, Sebastian and Redondo, Javier and Freese, Katherine and Wilczek, Frank},
	doi = {10.1016/j.physletb.2017.12.010},
	eprint = {1710.08910},
	journal = {Phys. Lett. B},
	pages = {64--72},
	primaryclass = {astro-ph.CO},
	title = {Dilute and dense axion stars},
	volume = {777},
	year = {2018}}

@article{Eby:2018dat,
	archiveprefix = {arXiv},
	author = {Eby, Joshua and Leembruggen, Madelyn and Street, Lauren and Suranyi, Peter and Wijewardhana, L. C. R.},
	doi = {10.1103/PhysRevD.98.123013},
	eprint = {1809.08598},
	journal = {Phys. Rev. D},
	pages = {123013},
	primaryclass = {hep-ph},
	title = {Approximation methods in the study of boson stars},
	volume = {98},
	year = {2018}}

@article{Eby:2019ntd,
	archiveprefix = {arXiv},
	author = {Eby, Joshua and Leembruggen, Madelyn and Street, Lauren and Suranyi, Peter and Wijewardhana, L. C. R.},
	doi = {10.1103/PhysRevD.100.063002},
	eprint = {1905.00981},
	journal = {Phys. Rev. D},
	pages = {063002},
	primaryclass = {hep-ph},
	title = {Global view of QCD axion stars},
	volume = {100},
	year = {2019}}

@article{Kusmartsev:2026cea,
    author = "Kusmartsev, Fedor V. and Beek, Joudy J. F. and Hughes, Jack C. M.",
    title = "{Catastrophe structure and stability of axion stars}",
    eprint = "2610.33549",
    archivePrefix = "arXiv",
    primaryClass = "hep-ph",
    doi = "10.1103/lh1m-4zyz",
    journal = "Phys. Rev. D",
    volume = "114",
    number = "8",
    pages = "083032",
    year = "2026"
}

@article{Evslin:2025qgc,
    author = "Evslin, Jarah and Roma{\'n}czukiewicz, Tomasz and Slawi{\'n}ska, Katarzyna and Wereszczynski, Andrzej",
    title = "{The universal floquet modes of (quasi)-breathers and oscillons}",
    eprint = "2511.03961",
    archivePrefix = "arXiv",
    primaryClass = "hep-th",
    doi = "10.1016/j.physletb.2025.140112",
    journal = "Phys. Lett. B",
    volume = "872",
    pages = "140112",
    year = "2026"
}

@article{Zhang:2025pgb,
    author = "Zhang, Hong-Yi and Arias, Paola and Cheek, Andrew and Schiappacasse, Enrico D. and Visinelli, Luca and Roszkowski, Leszek",
    title = "{Dark photon dark matter from flattened axion potentials}",
    eprint = "2507.20484",
    archivePrefix = "arXiv",
    primaryClass = "hep-ph",
    doi = "10.1007/JHEP10(2025)142",
    journal = "JHEP",
    volume = "10",
    pages = "142",
    year = "2025"
}

@article{Levkov:2016rkk,
	archiveprefix = {arXiv},
	author = {Levkov, D. G. and Panin, A. G. and Tkachev, I. I.},
	doi = {10.1103/PhysRevLett.118.011301},
	eprint = {1609.03611},
	journal = {Phys. Rev. Lett.},
	pages = {011301},
	primaryclass = {astro-ph.CO},
	title = {Relativistic axions from collapsing Bose stars},
	volume = {118},
	year = {2017}}

@article{Helfer:2016ljl,
	archiveprefix = {arXiv},
	author = {Helfer, Thomas and Marsh, David J. E. and Clough, Katy and Fairbairn, Malcolm and Lim, Eugene A. and Becerril, Ricardo},
	doi = {10.1088/1475-7516/2017/03/055},
	eprint = {1609.04724},
	journal = {JCAP},
	number = {03},
	pages = {055},
	primaryclass = {astro-ph.CO},
	title = {Black hole formation from axion stars},
	volume = {2017},
	year = {2017}}

@article{Michel:2018nzt,
	archiveprefix = {arXiv},
	author = {Michel, Florent and Moss, Ian G.},
	doi = {10.1016/j.physletb.2018.07.063},
	eprint = {1802.10085},
	journal = {Phys. Lett. B},
	pages = {9--13},
	primaryclass = {gr-qc},
	title = {Relativistic collapse of axion stars},
	volume = {785},
	year = {2018}}

@article{Fodor:2006zs,
	archiveprefix = {arXiv},
	author = {Fodor, Gyula and Forg{\'a}cs, P{\'e}ter and Grandcl{\'e}ment, Philippe and R{\'a}cz, Istv{\'a}n},
	doi = {10.1103/PhysRevD.74.124003},
	eprint = {hep-th/0609023},
	journal = {Phys. Rev. D},
	pages = {124003},
	title = {Oscillons and Quasi-breathers in the $\phi^4$ Klein-Gordon model},
	volume = {74},
	year = {2006}}

@article{Zhang:2020bec,
	archiveprefix = {arXiv},
	author = {Zhang, Hong-Yi and Amin, Mustafa A. and Copeland, Edmund J. and Saffin, Paul M. and Lozanov, Kaloian D.},
	doi = {10.1088/1475-7516/2020/07/055},
	eprint = {2004.01202},
	journal = {JCAP},
	number = {07},
	pages = {055},
	primaryclass = {hep-th},
	title = {Classical Decay Rates of Oscillons},
	volume = {2020},
	year = {2020}}

@article{Cyncynates:2021rtf,
	archiveprefix = {arXiv},
	author = {Cyncynates, David and Giurgica-Tiron, Tudor},
	doi = {10.1103/PhysRevD.103.116011},
	eprint = {2104.02069},
	journal = {Phys. Rev. D},
	pages = {116011},
	primaryclass = {hep-ph},
	title = {Structure of the oscillon: The dynamics of attractive self-interaction},
	volume = {103},
	year = {2021}}

@article{Levkov:2022egq,
	archiveprefix = {arXiv},
	author = {Levkov, D. G. and Maslov, V. E. and Nugaev, E. Ya. and Panin, A. G.},
	doi = {10.1007/JHEP12(2022)079},
	eprint = {2208.04334},
	journal = {JHEP},
	number = {12},
	pages = {079},
	primaryclass = {hep-th},
	title = {An Effective Field Theory for large oscillons},
	volume = {2022},
	year = {2022}}

@article{Honda:2001xg,
    author = "Honda, Ethan P. and Choptuik, Matthew W.",
    title = "{Fine structure of oscillons in the spherically symmetric phi**4 Klein-Gordon model}",
    eprint = "hep-ph/0110065",
    archivePrefix = "arXiv",
    doi = "10.1103/PhysRevD.65.084037",
    journal = "Phys. Rev. D",
    volume = "65",
    pages = "084037",
    year = "2002"
}

@article{Copeland:1995fq,
    author = "Copeland, Edmund J. and Gleiser, M. and Muller, H. -R.",
    title = "{Oscillons: Resonant configurations during bubble collapse}",
    eprint = "hep-ph/9503217",
    archivePrefix = "arXiv",
    reportNumber = "SUSX-TH-95-3-3, FERMILAB-PUB-95-021-A, DART-HEP-95-01",
    doi = "10.1103/PhysRevD.52.1920",
    journal = "Phys. Rev. D",
    volume = "52",
    pages = "1920--1933",
    year = "1995"
}

@article{Amin:2010jq,
	archiveprefix = {arXiv},
	author = {Amin, Mustafa A. and Shirokoff, David},
	doi = {10.1103/PhysRevD.81.085045},
	eprint = {1002.3380},
	journal = {Phys. Rev. D},
	pages = {085045},
	primaryclass = {astro-ph.CO},
	title = {Flat-top oscillons in an expanding universe},
	volume = {81},
	year = {2010}}

@article{Peccei:1977hh,
	author = {Peccei, R. D. and Quinn, Helen R.},
	journal = {Phys. Rev. Lett.},
	pages = {1440},
	title = {CP Conservation in the Presence of Pseudoparticles},
	volume = {38},
	year = {1977}}

@article{Weinberg:1977ma,
	author = {Weinberg, Steven},
	journal = {Phys. Rev. Lett.},
	pages = {223},
	title = {A New Light Boson?},
	volume = {40},
	year = {1978}}

@article{Wilczek:1977pj,
	author = {Wilczek, Frank},
	journal = {Phys. Rev. Lett.},
	pages = {279},
	title = {Problem of Strong P and T Invariance in the Presence of Instantons},
	volume = {40},
	year = {1978}}

@article{Preskill:1982cy,
	author = {Preskill, John and Wise, Mark B. and Wilczek, Frank},
	journal = {Phys. Lett. B},
	pages = {127},
	title = {Cosmology of the Invisible Axion},
	volume = {120},
	year = {1983}}

@article{Abbott:1982af,
	author = {Abbott, L. F. and Sikivie, P.},
	journal = {Phys. Lett. B},
	pages = {133},
	title = {A Cosmological Bound on the Invisible Axion},
	volume = {120},
	year = {1983}}

@article{Dine:1982ah,
	author = {Dine, Michael and Fischler, Willy},
	journal = {Phys. Lett. B},
	pages = {137},
	title = {The Not So Harmless Axion},
	volume = {120},
	year = {1983}}

@article{Kaup:1968zz,
	author = {Kaup, David J.},
	journal = {Phys. Rev.},
	pages = {1331},
	title = {Klein-Gordon Geon},
	volume = {172},
	year = {1968}}

@article{Ruffini:1969qy,
	author = {Ruffini, Remo and Bonazzola, Silvano},
	journal = {Phys. Rev.},
	pages = {1767},
	title = {Systems of Self-Gravitating Particles in General Relativity and the Concept of an Equation of State},
	volume = {187},
	year = {1969}}

@article{Seidel:1991zh,
	author = {Seidel, Edward and Suen, Wai-Mo},
	journal = {Phys. Rev. Lett.},
	pages = {1659},
	title = {Oscillating soliton stars},
	volume = {66},
	year = {1991}}

@article{Tkachev:1991ka,
	author = {Tkachev, Igor I.},
	journal = {Phys. Lett. B},
	pages = {289},
	title = {On the possibility of Bose star formation},
	volume = {261},
	year = {1991}}

@article{Visinelli:2021uve,
	archiveprefix = {arXiv},
	author = {Visinelli, Luca},
	eprint = {2109.05481},
	journal = {Int. J. Mod. Phys. D},
	pages = {2130006},
	primaryclass = {gr-qc},
	title = {Boson Stars and Oscillatons: A Review},
	volume = {30},
	year = {2021}}

@article{Hertzberg:2018zte,
	archiveprefix = {arXiv},
	author = {Hertzberg, Mark P. and Schiappacasse, Enrico D.},
	eprint = {1805.00430},
	journal = {JCAP},
	number = {11},
	pages = {004},
	primaryclass = {hep-ph},
	volume = {2018},
	year = {2018}}

@misc{DASQ,
  author  = {Visinelli, Luca},
  title   = {{DASQ}: Dense Axion Star Quasibreathers},
  year    = {2026},
  version = {1.0.0}
}

\clearpage
\onecolumngrid
\begin{center}
\textbf{\large Radial Instability in QCD Axion Quasibreathers}\\[0.08in]
{\it\large Supplemental Material}\\[0.05in]
{Luca Visinelli}
\end{center}
\setcounter{secnumdepth}{2}
\setcounter{section}{0}
\setcounter{equation}{0}
\setcounter{figure}{0}
\setcounter{table}{0}
\renewcommand{\thesection}{S\arabic{section}}
\renewcommand{\thesubsection}{S\arabic{section}.\arabic{subsection}}
\renewcommand{\theequation}{S\arabic{equation}}
\renewcommand{\thefigure}{S\arabic{figure}}
\renewcommand{\thetable}{S\arabic{table}}
\renewcommand{\theHsection}{supp.\arabic{section}}
\renewcommand{\theHsubsection}{supp.\arabic{section}.\arabic{subsection}}
\renewcommand{\theHequation}{supp.\arabic{equation}}
\renewcommand{\theHfigure}{supp.\arabic{figure}}
\renewcommand{\theHtable}{supp.\arabic{table}}

\section{Einstein--Klein--Gordon equations and quasibreather construction}
\label{app:ekg}

We consider a real scalar field $a=f_a\theta$ coupled to gravity, with metric signature $(-,+,+,+)$. The action and field equations are
\begin{align}
    S&=\int {\rm d}^4x\sqrt{-g}\left[\frac{R}{16\pi G}-\frac12g^{\mu\nu}\partial_\mu a\partial_\nu a-V(a)\right],
    \label{eq:action}\\
    G_{\mu\nu}&=8\pi G T_{\mu\nu},\qquad \Box a-V_{,a}=0,\nonumber\\
    T_{\mu\nu}&=\partial_\mu a\partial_\nu a-g_{\mu\nu}\left[\frac12(\partial a)^2+V(a)\right].
    \label{eq:einstein}
\end{align}
In spherical symmetry, we adopt polar areal coordinates and introduce the dimensionless variables $\tau=m_at$ and $x=m_ar$, so that
\begin{equation}
    m_a^2{\rm d}s^2=-\alpha^2{\rm d}\tau^2+A^2{\rm d}x^2+x^2{\rm d}\Omega^2.
    \label{eq:metric}
\end{equation}
Defining $\Pi=(A/\alpha)\theta_\tau$ and $\Phi=\theta_x$, the dimensionless Misner--Sharp mass $\mathcal M=m_aM/f_a^2$ satisfies
\begin{align}
    A^{-2}&=1-\frac{2\beta\mathcal M}{x},\nonumber\\
    \mathcal M'&=4\pi x^2\left[\frac{\Pi^2+\Phi^2}{2A^2}+U(\theta)\right],
    \label{eq:massconstraint}\\
    \frac{\alpha'}{\alpha}&=\frac{A^2-1}{2x}+2\pi\beta x(\Pi^2+\Phi^2)-4\pi\beta xA^2U(\theta),
    \label{eq:lapse}
\end{align}
where $\beta=Gf_a^2$ and primes denote radial derivatives. The scalar evolution equations are
\begin{equation}
    \theta_\tau=\frac{\alpha}{A}\Pi,\qquad
    \Pi_\tau=\frac{1}{x^2}\partial_x\left(x^2\frac{\alpha}{A}\Phi\right)-\alpha A U'(\theta).
    \label{eq:ekgscalar}
\end{equation}
Regularity requires $\mathcal M(0)=0$ and $\Phi(0)=0$, while the lapse is normalized to asymptotic time in a vacuum exterior. The metric generally oscillates with the real scalar field, and no static lapse is assumed.

Small gravitational compactness does not necessarily justify neglecting gravity in a weakly bound configuration. For the representative quasibreather with $\theta_{\rm core}=2$, the dimensionless Misner--Sharp mass reduces at leading order to the enclosed flat spacetime energy, $\mathcal M(X)\simeq\mathcal E_X$. We define $X_{90}$ as the radius enclosing $90\%$ of the initial energy of the unperturbed reference configuration, including the exponentially decaying fundamental tail. For this benchmark, the quasibreather is constructed within $X_{\rm b}=60$ and evolved on a domain extending to $X_{\rm box}=200$. We obtain $X_{90}\simeq17.0$ and $\mathcal E_{X_{90}}(0)\simeq2.0\times10^3$. The gravitational potential scale associated with the enclosed mass is
\begin{equation}
    \frac{\beta\mathcal M(X_{90})}{X_{90}}\simeq\frac{\beta\mathcal E_{X_{90}}(0)}{X_{90}}\simeq7.8\times10^{-15}\,,
    \label{eq:gravity_estimate}
\end{equation}
for $f_a=10^{11}\,\mathrm{GeV}$. Contributions from the exterior energy distribution modify the full Newtonian potential, but its characteristic scale remains of order $10^{-14}$ for this benchmark, much smaller than the frequency detuning $1-\omega\simeq4.4\times10^{-3}$. Gravity is consequently negligible in the local nonlinear evolution of this configuration. At fixed dimensionless field profile, the gravitational potential scales as $f_a^2$, so that the enclosed-mass contribution reaches $1\%$ of the frequency detuning at $f_a\simeq7.5\times10^{15}\,\mathrm{GeV}$.

\begin{figure}[tbh]
    \centering
    \includegraphics[width=0.65\textwidth]{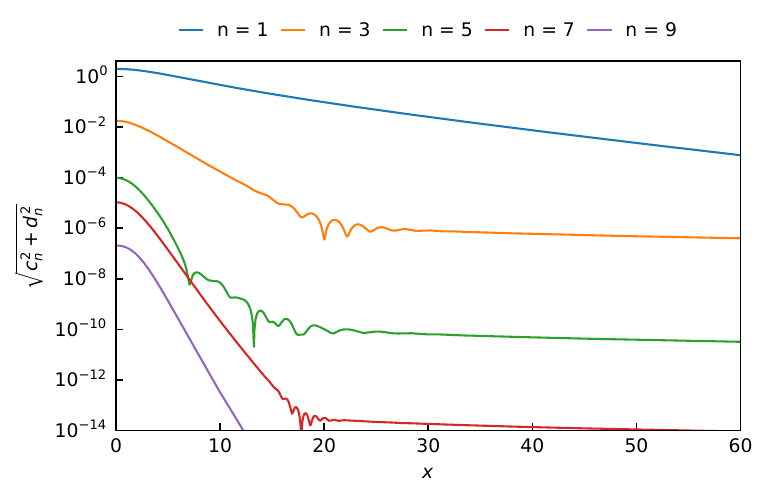}
    \caption{Radial amplitudes of the first five odd harmonics of the QCD axion quasibreather with $\theta_{\rm core}=2$ and $\omega\simeq0.995647$. The fundamental mode is localized, while the higher harmonics exhibit oscillatory radiative tails with decreasing amplitudes.}
    \label{fig:Quasibreather_harmonics}
\end{figure}

The dilute regime has a different balance of dynamical terms. Expanding the chiral potential gives the attractive quartic coupling $\lambda_4=-1+3c_z<0$, whose leading contribution to the nonrelativistic dynamics scales as $|\lambda_4|\theta_{\rm core}^2/16$. Near the critical mass, where $\theta_{\rm core}\simeq6.9\times10^{-7}$, this contribution is of order $10^{-14}$ and is comparable to the gravitational potential. Although gravity remains weak, it determines the equilibrium structure and contributes to radial stability. We use the flat spacetime Klein--Gordon equation for nonlinear quasibreathers while retaining gravity in the Gross--Pitaevskii--Poisson description of dilute axion stars. The scalar force and its derivative are evaluated from the full chiral potential in Eq.~\eqref{eq:potential}. The quasibreather background is constructed using the odd harmonic expansion in Eq.~\eqref{eq:background}, consistent with the symmetry $\bar\theta(\tau+\pi/\omega,x)=-\bar\theta(\tau,x)$. The projected system fixes the central amplitude $\theta_{\rm core}=c_1(0)$ and imposes $d_1(x)=0$. Regularity is imposed at the origin, and outgoing conditions are enforced for the propagating harmonics $n\omega>1$. For the bound fundamental, defining $u_1=xc_1$, we impose
\begin{equation}
    u_1'(X_{\rm b})+\sqrt{1-\omega^2}\,u_1(X_{\rm b})=0\,,
\end{equation}
at the construction radius $X_{\rm b}$, matching the exponentially decaying solution of the free exterior equation. We use fourth-order radial differences and check the sensitivity to the construction radius separately. Figure~\ref{fig:Quasibreather_harmonics} shows the radial structure of the benchmark configuration. The third harmonic dominates the radiative component, while the fifth, seventh, and ninth harmonics give much smaller contributions.

The omitted fundamental sine equation and unresolved harmonics leave a nonzero residual in the full Klein--Gordon equation. Expanding $\theta=\bar\theta+\eta$ gives
\begin{equation}
    \left[\partial_\tau^2-\nabla_x^2+U''(\bar\theta)\right]\eta
    =-\left[\partial_\tau^2\bar\theta-\nabla_x^2\bar\theta+U'(\bar\theta)\right]
    -\frac12U'''(\bar\theta)\eta^2+\mathcal O(\eta^3).
    \label{eq:forced}
\end{equation}
The homogeneous operator determines the Floquet instability of the background, while the residual can excite the unstable mode. The Floquet prediction applies while the nonlinear reference remains sufficiently close to this background. In the nonlinear tests, differences between perturbed trajectories suppress their common drift to leading order and isolate the growing mode. During the initial growth interval $25\leq\tau\leq75$, the cycle-averaged reference core energy differs from its initial value by approximately $0.15\%$, while its relative variation over this interval is less than $10^{-6}$. The measured amplification agrees with the Floquet prediction. For the quasibreather, the enclosed energy and outward power defined in Eq.~\eqref{eq:energy} satisfy
\begin{equation}
	\frac{{\rm d}\mathcal E_X[\bar\theta]}{{\rm d}\tau} + \mathcal P_X[\bar\theta] = 4\pi\int_0^X{\rm d}x\,x^2\left[\partial_\tau^2\bar\theta-\nabla_x^2\bar\theta+U'(\bar\theta)\right]\partial_\tau\bar\theta\,.
	\label{eq:residualwork}
\end{equation}
Since the cycle average of the energy derivative vanishes for a periodic profile, the mean outward power must be balanced by the work associated with the Klein--Gordon residual. This provides a consistency check of the harmonic construction without implying that the quasibreather is an exact isolated solution. For $\theta_{\rm core}=2$, the construction with $X_{\rm b}=60$, $\Delta x=0.05$, and odd harmonics through $n=9$ gives a projected root mean square (rms) residual of $1.8\times10^{-11}$. The full Klein--Gordon residual, evaluated with the evolution stencil and normalized by the field rms inside $x\leq20$ using the radial volume measure, is $3.0\times10^{-7}$. The omitted fundamental sine coefficient has a normalized amplitude of $4.3\times10^{-7}$, contributing $3.0\times10^{-7}$ to the cycle-averaged rms residual. Truncating the background at $n=7$ instead gives a full residual of $1.2\times10^{-6}$. The third harmonic dominates the outgoing boundary power, $\langle\mathcal P_{\rm out}\rangle\simeq3.0\times10^{-8}$, while the higher harmonics contribute less than $2\times10^{-8}$ of the total power. At $X=30$, the cycle-averaged residual work and outward flux differ by approximately $2.7\times10^{-7}$ in relative terms. Halving the grid spacing reduces this discrepancy to $8.3\times10^{-8}$. The local mean flux at $X=30$ exceeds the outgoing boundary power by approximately $3.5\%$, consistent with the radial dependence of the residual work in Eq.~\eqref{eq:residualwork}. The cycle-averaged outgoing power is obtained directly from the amplitudes of the propagating harmonics at the construction boundary,
\begin{equation}
    \left\langle\mathcal P_{\rm out}\right\rangle=2\pi X_{\rm b}^2\sum_{\substack{n\geq3\\n\ {\rm odd}}} n\omega\sqrt{n^2\omega^2-1} \left[c_n^2(X_{\rm b})+d_n^2(X_{\rm b})\right]\,.
    \label{eq:outgoing_power}
\end{equation}
Here $\sqrt{n^2\omega^2-1}$ is the dimensionless radial wave number of each outgoing harmonic. Cross terms between different harmonics vanish upon averaging over one background period.

Table~\ref{tab:leak} summarizes the convergence of the frozen radiation estimate with radial resolution $\Delta x$ and harmonic truncation $n_{\max}$, using $128$ temporal sampling points to evaluate cycle averages. The enclosed energy is evaluated within $X=30$, beyond the nonlinear core, while the outgoing power is determined from the propagating harmonics at the construction boundary. The enclosed energy $\langle\mathcal E_{30}\rangle\simeq2175$ and the nominal radiation timescale $\tau_{\rm rad}\simeq7.2\times10^{10}$ remain nearly unchanged under refinement. The large separation between the radiation and instability timescales is insensitive to the numerical resolution considered here. As a separate check in the strongly bound regime, we adopt $z=0.47$ and evolve a chiral quasibreather with $\theta_{\rm core}=9.2$ and initial frequency $\omega\simeq0.600$. The normalized Klein--Gordon residual of the initial profile within the core is approximately $6\%$. Accounting for the approximate propagation delay between the core and the extraction sphere, we find a minimum in the radiated power near $\omega\simeq0.63$, in qualitative agreement with Ref.~\cite{Cyncynates:2021rtf}. The inferred frequency depends on the propagation delay prescription, and this comparison does not provide an independent determination of the oscillon lifetime.

\begin{table}[t]
    \caption{\label{tab:leak}Convergence of the frozen radiation diagnostic for $\theta_{\rm core}=2$ at fixed construction radius $X_{\rm b}=60$. The local energy flux and enclosed energy are evaluated at $X=30$.}
    \begin{ruledtabular}
    \begin{tabular}{ccccc}
    $\Delta x$ & $n_{\max}$ & $10^8\langle\mathcal P_{30}\rangle$ & $10^8\langle\mathcal P_{\rm out}\rangle$ & $10^{-10}\tau_{\rm rad}$\\
    0.100 & 9 & 3.13924 & 3.02998 & 7.179\\
    0.050 & 9 & 3.13958 & 3.03335 & 7.171\\
    0.025 & 9 & 3.13958 & 3.03354 & 7.171\\
    0.050 & 7 & 3.13958 & 3.03335 & 7.171
    \end{tabular}
    \end{ruledtabular}
\end{table}

The mass--radius relation of the radiating quasibreathers requires a finite integration radius. In the numerical analysis used for Fig.~\ref{fig:mass_radius}, the construction radius varies with the central amplitude as $X_{\rm b}\simeq\max(60,210/\theta_{\rm core})$. We define the mass as the field energy averaged over an oscillation cycle,
\begin{equation}
    M=\frac{f_a^2}{m_a}\left\langle\mathcal E_{\bar X}\right\rangle,\qquad
    \bar X=\frac{8}{\sqrt{1-\omega^2}}\,.
\end{equation}
The corresponding radius $R_{90}$ encloses $90\%$ of the cycle-averaged energy. Over the range $0.1\leq\theta_{\rm core}\leq3.2$, reducing the integration radius from eight to six fundamental decay lengths changes $M$ and $R_{90}$ by at most $0.012\%$ and $0.035\%$, respectively. Doubling the radial grid spacing changes these quantities by less than $0.001\%$ and $0.003\%$, respectively. The radius used in the nonlinear evolutions is instead defined from the initial energy distribution of the prepared reference configuration and is held fixed throughout the evolution. For $\theta_{\rm core}=2$, the two prescriptions give $m_aR_{90}\simeq16.94$ and $X_{90}\simeq17.02$, respectively.

\section{Floquet analysis and weak binding instability}
\label{app:modes}

For radial perturbations, we write $u=x\eta=e^{s\tau}\sum_n u_n(x)e^{in\omega\tau}$. Denoting by $W_j(x)$ the temporal Fourier coefficients of $U''(\bar\theta)-1$, the linearized Klein--Gordon equation becomes
\begin{equation}
    u_n''=\left[1+(s+in\omega)^2\right]u_n+\sum_m W_{n-m}(x)u_m\,.
    \label{eq:floquet}
\end{equation}
Regularity requires $u_n(0)=0$, while at an exterior matching radius $X$ we impose
\begin{equation}
    u_n'(X)+\sqrt{1+(s+in\omega)^2}\,u_n(X)=0\,.
    \label{eq:outgoing}
\end{equation}
We choose the square-root branch with positive real part for ${\rm Re}\,s>0$, corresponding to outgoing propagating modes and exponentially decaying bound modes. Growing modes are identified by matching the regular interior solutions to the exterior solutions, with growth rate $\gamma={\rm Re}\,s$. Since $U''(\bar\theta)$ is periodic under a shift of the background by half period, the even and odd temporal sidebands decouple.

Table~\ref{tab:floquet_convergence} summarizes the convergence tests for $\theta_{\rm core}=2$. Our reference calculation uses a background construction radius $X_{\rm b}=60$, a radial grid spacing $\Delta x=0.05$, and odd background harmonics through $n=9$. We retain odd perturbation sidebands through $|n|=5$ and impose Eq.~\eqref{eq:outgoing} at $X=X_{\rm b}-4$. Extending the perturbation sidebands to $|n|=7$ changes the growth rate by less than $4\times10^{-11}$, while extending the background harmonics to $n=11$ produces no appreciable change at the numerical precision considered here. Varying $X_{\rm b}$ between $40$ and $80$ changes the growth rate by less than $2\times10^{-9}$. Successively halving the background grid spacing from $\Delta x=0.2$ reduces the absolute differences between consecutive estimates of $\gamma$ from $3.9\times10^{-7}$ to $2.4\times10^{-8}$ and $1.5\times10^{-9}$, consistent with fourth-order convergence.

\begin{table}[tbh]
    \centering
    \caption{Convergence of the outgoing Floquet growth rate for $\theta_{\rm core}=2$. The background is constructed within $X_{\rm b}$ with radial grid spacing $\Delta x$, retaining odd harmonics through $n_{\rm b}$. The perturbation equations include odd sidebands through $|n|=n_{\max}$, with exterior matching at $X=X_{\rm b}-4$. The last column gives the growth rate obtained independently from the monodromy operator on the same background, where available.}
    \label{tab:floquet_convergence}
    \begin{ruledtabular}
    \begin{tabular}{cccccc}
    $X_{\rm b}$ & $\Delta x$ & $n_{\rm b}$ & $n_{\max}$ & $\gamma_{\rm Floquet}$ & $\gamma_{\rm mono}$ \\
    \hline
    60 & 0.200 & 9 & 5 & 0.03220489581 & --- \\
    60 & 0.100 & 9 & 5 & 0.03220450632 & --- \\
    60 & 0.050 & 9 & 5 & 0.03220448182 & 0.03220448850 \\
    60 & 0.025 & 9 & 5 & 0.03220448029 & --- \\
    \hline
    40 & 0.050 & 9 & 5 & 0.03220448058 & 0.03220402846 \\
    80 & 0.050 & 9 & 5 & 0.03220448182 & --- \\
    \hline
    60 & 0.050 & 7  & 5 & 0.03220448183 & 0.03220448847 \\
    60 & 0.050 & 11 & 5 & 0.03220448182 & --- \\
    60 & 0.050 & 9  & 7 & 0.03220448179 & --- \\
    \end{tabular}
    \end{ruledtabular}
\end{table}

As an independent numerical check, we evolve the linearized field variables $(u,u_\tau)$ over one background period $T_\tau=2\pi/\omega$, using an absorbing exterior and Arnoldi iteration to extract the leading Floquet multiplier $\mu$ of the monodromy operator~\cite{Barkley_Henderson_1996}. The corresponding growth rate is $\gamma_{\rm mono}=T_\tau^{-1}\ln|\mu|$. We use fourth-order spatial differences with radial spacing $0.1$ and fourth-order Runge--Kutta time integration with $\Delta\tau\simeq0.025$. An absorbing layer occupies the outermost ten radial units and follows the cubic profile of Eq.~\eqref{eq:absorber}, with the prefactor $1.5$ replaced by $2.0$. This method does not require a Fourier expansion of the perturbations. For the reference background, the two calculations agree to within $2.1\times10^{-7}$ in relative terms. The larger relative discrepancy of $1.4\times10^{-5}$ at $X_{\rm b}=40$ is consistent with the sensitivity of the monodromy calculation to the finite radial domain and its absorbing boundary.

To examine the correspondence with the dilute gravitational instability, we use the nonrelativistic complex envelope $\psi$, defined by $\theta\simeq[\psi e^{-i\tau}+\psi^*e^{i\tau}]/\sqrt{2}$, which describes the slowly varying amplitude and phase of the real axion field. A stationary configuration has $\psi=e^{-i\epsilon\tau}\phi(x)$, where $\phi$ is real and $\epsilon=\omega-1<0$ is the frequency shift. We perturb this solution as $\psi=e^{-i\epsilon\tau}[\phi+e^{\gamma\tau}(p_{\rm N}+iq_{\rm N})]$, where $p_{\rm N}$ and $q_{\rm N}$ describe the amplitude and phase perturbations. The linearized GPP equations give
\begin{align}
    \gamma p_{\rm N} & = \left(-\frac12\nabla_x^2+\Phi_N-\epsilon+\frac{\lambda_4}{8}\phi^2\right) q_{\rm N}\,,\nonumber\\
    \gamma q_{\rm N} &=-\left(-\frac12\nabla_x^2+\Phi_N-\epsilon+\frac{3\lambda_4}{8}\phi^2\right)p_{\rm N} - \phi\,\delta\Phi_N[p_{\rm N}]\,,\nonumber\\
    \nabla_x^2\delta\Phi_N[p_{\rm N}]&=8\pi\beta\phi p_{\rm N}\,.
    \label{eq:bdg}
\end{align}
The perturbation of the gravitational potential must be retained when determining the radial stability of dilute axion stars. We treat the neutral phase direction separately. Defining $g=|\lambda_4|/8$ and $\kappa=g\theta_{\rm core}/\sqrt{2\beta}$, we find the maximum of the stationary mass at $\kappa\simeq2.55291$. Extrapolating the squared radial eigenvalue to zero grid spacing using $400$ and $800$ interior grid points, we locate its zero crossing at $\kappa\simeq2.55292$. The two determinations agree to within $4.0\times10^{-6}$, and the radial mode is marginal at the maximum mass of the dilute sequence.

At larger amplitudes, while the field remains sufficiently weak, attractive self-interactions dominate gravity and the system approaches the cubic nonlinear Schr\"odinger limit. Setting $\phi(x)=(\theta_{\rm core}/\sqrt{2})f(\xi)$, with $\xi=\theta_{\rm core}\sqrt{g/2}\,x$ and $\zeta=(g\theta_{\rm core}^2/2)\tau$, removes the explicit amplitude dependence from the leading stationary and perturbation equations. We solve the gravity-free stationary problem with $f(0)=1$ and a decaying exterior, and discretize the radial perturbation equations using fourth-order finite differences. The resulting dimensionless growing eigenvalue $\Lambda\simeq0.29230262$ gives
\begin{equation}
    \gamma=C_{\rm NLS}\theta_{\rm core}^2\,,\qquad C_{\rm NLS}=\frac{g\Lambda}{2}\simeq0.006258671\,.
    \label{eq:nls_growth}
\end{equation}
The coefficient $C_{\rm NLS}$ is determined independently of the relativistic Floquet calculation. The dependence of the cubic growth rate on the light quark mass ratio enters entirely through the quartic coupling,
\begin{equation}
    C_{\rm NLS}(z)=\frac{\Lambda}{16}
    \left[1-\frac{3z}{(1+z)^2}\right].
\end{equation}
Varying $z$ by $\pm0.03$ around the reference value $z=0.48$ changes $C_{\rm NLS}$ by approximately $4\%$, substantially more than the numerical uncertainty in the determination of $\Lambda$.

\begin{figure}[tbh]
    \centering
    \includegraphics[width=0.65\textwidth]{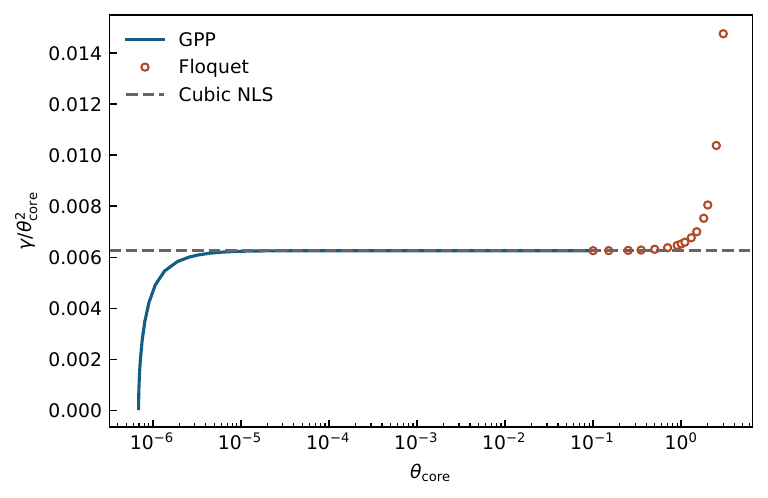}
    \caption{Radial instability growth rate normalized by the squared central amplitude. The solid curve shows the self-gravitating GPP result, the open circles denote the outgoing chiral Floquet modes, and the dashed line gives the cubic nonlinear Schr\"odinger prediction $C_{\rm NLS}\simeq0.00626$. The GPP growth rate vanishes at the dilute critical point and approaches the cubic limit as gravity becomes subdominant. The relativistic growth rate exceeds the cubic prediction by $0.036\%$ at $\theta_{\rm core}=0.1$ and by $28.6\%$ at $\theta_{\rm core}=2$.}
    \label{fig:critical_mode}
\end{figure}

Figure~\ref{fig:critical_mode} compares the GPP and outgoing chiral Floquet growth rates normalized by $\theta_{\rm core}^2$. The numerical continuation includes 50 stationary GPP configurations and their radial modes over $6.63\times10^{-7}\leq\theta_{\rm core}\leq0.1$, of which 49 have a positive growth rate. At $\theta_{\rm core}=0.1$, the outgoing chiral calculation gives $\gamma=6.260938\times10^{-5}$, compared with the cubic prediction $6.258671\times10^{-5}$, a relative excess of $3.6\times10^{-4}$. At $\theta_{\rm core}=2$, this excess increases to $28.6\%$.

We also compare the radial eigenfunctions at $\theta_{\rm core}=0.1$. With the Fourier convention adopted in Eq.~\eqref{eq:floquet}, the fundamental component $u_{+1}$ multiplying $e^{i\omega\tau}$ corresponds in the nonrelativistic limit, up to normalization, to $v_{\rm N}=x(p_{\rm N}-iq_{\rm N})$. We define their normalized overlap as
\begin{equation}
    \mathcal O=\frac{\left|\int {\rm d}x\,u_{+1}^*(x)v_{\rm N}(x)\right|}{\left[\int {\rm d}x\,|u_{+1}(x)|^2\int {\rm d}x\,|v_{\rm N}(x)|^2\right]^{1/2}}\,.
    \label{eq:mode_overlap}
\end{equation}
For a quasibreather construction radius $X_{\rm b}=1888$ and grid spacing $\Delta x=0.2$, increasing the number of interior GPP grid points from $400$ to $1200$ reduces $1-\mathcal O$ from $2.8\times10^{-7}$ to $2.3\times10^{-9}$. The agreement of the radial eigenfunctions and growth rates identifies the same unstable mode in the common weak binding regime.

Table~\ref{tab:floquet_scan} lists the outgoing Floquet growth rates used in Figs.~\ref{fig:instability} and~\ref{fig:critical_mode}. For this scan, we retain odd background harmonics through $n=7$ for $\theta_{\rm core}<1.5$ and $n=9$ otherwise. The perturbation expansion includes odd sidebands through $|n|=3$ for $\theta_{\rm core}<0.9$ and $|n|=5$ otherwise. Exterior matching is imposed at $X=X_{\rm b}-2$. The coefficients in Eq.~\eqref{eq:weak_fit} are obtained by a least-squares fit to $\gamma/(C_{\rm NLS}\theta_{\rm core}^2)-1$ using the eight configurations with $\theta_{\rm core}\leq1$, keeping $C_{\rm NLS}$ fixed at its independently calculated value. The maximum relative difference between the fitted and numerical growth rates is $7.6\times10^{-5}$.

\begin{table}[t]
    \centering
    \caption{Fundamental frequency and outgoing radial Floquet growth rate of chiral QCD axion quasibreathers for $z=0.48$. The construction radius and radial grid spacing are denoted by $X_{\rm b}$ and $\Delta x$, respectively. The last column approaches the cubic nonlinear Schr\"odinger prediction $C_{\rm NLS}\simeq0.006258671$ in the weak binding limit.}
    \label{tab:floquet_scan}
    \begin{ruledtabular}
    \begin{tabular}{cccccc}
    $\theta_{\rm core}$ & $X_{\rm b}$ & $\Delta x$ & $\omega$ & $\gamma$ & $\gamma/\theta_{\rm core}^2$ \\
    0.10 & 1888 & 0.20 & 0.999988619 & 0.00006260938 & 0.006260938 \\
    0.15 & 1258 & 0.20 & 0.999974395 & 0.00014093512 & 0.006263783 \\
    0.25 & 756  & 0.20 & 0.999928888 & 0.00039206041 & 0.006272967 \\
    0.35 & 540  & 0.20 & 0.999860663 & 0.00077015428 & 0.006286974 \\
    0.50 & 378  & 0.10 & 0.999715830 & 0.00157941990 & 0.006317680 \\
    0.70 & 270  & 0.10 & 0.999443795 & 0.00312574886 & 0.006379079 \\
    0.90 & 210  & 0.10 & 0.999082470 & 0.00523965467 & 0.006468709 \\
    1.00 & 189  & 0.10 & 0.998868801 & 0.00652640733 & 0.006526407 \\
    1.10 & 172  & 0.10 & 0.998633495 & 0.00797911963 & 0.006594314 \\
    1.30 & 146  & 0.10 & 0.998099557 & 0.01143649045 & 0.006767154 \\
    1.50 & 126  & 0.05 & 0.997484917 & 0.01575775892 & 0.007003448 \\
    1.80 & 105  & 0.05 & 0.996426950 & 0.02439921422 & 0.007530622 \\
    2.00 & 94.5 & 0.05 & 0.995647013 & 0.03220448186 & 0.008051120 \\
    2.50 & 75.5 & 0.05 & 0.993570248 & 0.06487353311 & 0.010379765 \\
    3.00 & 63   & 0.05 & 0.991609802 & 0.13278760101 & 0.014754178 \\
    \end{tabular}
    \end{ruledtabular}
\end{table}

\section{Nonlinear evolution and energy transport}
\label{app:nonlinear}

We perform full nonlinear Klein--Gordon evolutions for two quasibreathers with $\theta_{\rm core}=2$ and $1$, using a separately prepared background and unstable mode for each. For $\theta_{\rm core}=2$, the background is constructed with odd harmonics through $n=9$ on a radial grid with spacing $\Delta x=0.05$ extending to $X_{\rm b}=60$. We evolve the rescaled field $w=x\theta$ using fourth-order centered spatial differences and a fourth-order Runge--Kutta scheme for time integration. The evolution domain extends to $X_{\rm box}=200$, with an absorbing region beginning at $x=160$, outside both the initial core radius $X_{90}\simeq17.0$ and the energy extraction sphere $X=40$. We compare evolution grid spacings $h=0.10$ and $0.05$, with time step $\Delta\tau=h/4$. To prepare initial data with finite energy, we smoothly reduce the higher background harmonics to zero over $16<x<26$ and the perturbation tail over $27<x<35$. The exponentially decaying fundamental is retained beyond the construction radius. The same background preparation is used for the reference and perturbed trajectories and is distinct from the outgoing boundary conditions used in the spectral calculation.

For a cutoff region $x_1<x<x_2$, we multiply the corresponding radial profiles by the smooth function
\begin{equation}
    W(x;x_1,x_2)=
    \begin{cases}
        1, & x\leq x_1\,,\\
        1-s^2(3-2s), & x_1<x<x_2\,,\\
        0, & x\geq x_2\,,
    \end{cases}
    \qquad
    s=\frac{x-x_1}{x_2-x_1}\,.
    \label{eq:radial_cutoff}
\end{equation}
Both $W$ and its first derivative are continuous across the boundaries of the cutoff region. The same prescription is applied to the field and its time derivative.

To suppress reflections from the outer boundary, we include a damping term $-\sigma(x)\partial_\tau w$ in the evolution equation for $\partial_\tau^2w$, with
\begin{equation}
    \sigma(x)=
    \begin{cases}
        0, & x\leq X_{\rm abs}\,,\\
        \displaystyle 1.5\left(\frac{x-X_{\rm abs}}{X_{\rm box}-X_{\rm abs}}\right)^3,
        & X_{\rm abs}<x\leq X_{\rm box}\,.
    \end{cases}
    \label{eq:absorber}
\end{equation}
Here $X_{\rm abs}$ denotes the inner radius of the absorbing region. We impose $w(\tau,X_{\rm box})=0$ at the outer boundary and account for the energy removed by the damping term when monitoring energy conservation.

The unstable Floquet eigenfunction determines consistent initial perturbations of both the scalar field and its time derivative,
\begin{equation}
    \eta(0,x)=\mathcal N\,{\rm Re}\sum_n\frac{u_n(x)}{x}\,,\qquad \partial_\tau\eta(0,x)=\mathcal N\,{\rm Re}\sum_n(s+in\omega)\frac{u_n(x)}{x}\,,
    \label{eq:cauchy}
\end{equation}
where $s=\gamma>0$ is the Floquet exponent of the unstable mode and $\mathcal N$ fixes its normalization. We impose the conjugation symmetry $u_{-n}=u_n^*$ and fix the overall sign of the eigenfunction by requiring $\eta(0,0)>0$ in both benchmarks. The same smooth radial cutoff is applied to the field perturbation and its time derivative before normalization. We denote by $\theta_{\rm ref}(\tau,x)$ the solution of the full nonlinear Klein--Gordon equation obtained by evolving the prepared quasibreather without an added perturbation. The perturbed trajectories are initialized as $\theta_\pm(0,x)=\theta_{\rm ref}(0,x)\pm|\delta|\eta(0,x)$, with the corresponding time derivatives perturbed by the same sign and amplitude. For each Klein--Gordon benchmark, we normalize the unstable Floquet mode to the initial reference field within its corresponding $90\%$ energy radius $X_{90}$,
\begin{equation}
    \int_0^{X_{90}}{\rm d}x\,x^2\eta^2(0,x)=\int_0^{X_{90}}{\rm d}x\,x^2\theta_{\rm ref}^2(0,x)\,.
    \label{eq:normalization}
\end{equation}
The two initial radii are $X_{90}\simeq17.0$ and $33.5$, respectively, which we adopt as fixed grid radii in the nonlinear evolutions. The same normalization factor multiplies the initial field perturbation and its time derivative in Eq.~\eqref{eq:cauchy}. The nonlinear Schr\"odinger comparison discussed below instead uses particle number diagnostics.

\begin{figure}[tbh]
    \centering
    \includegraphics[width=0.62\textwidth]{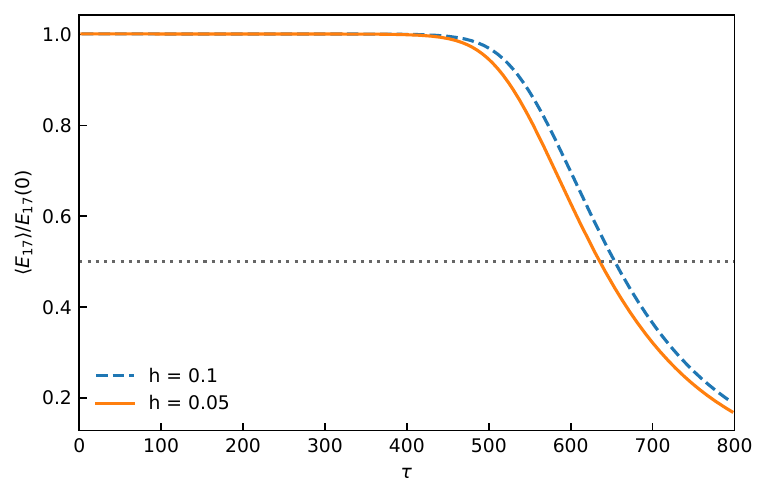}
    \caption{Cycle-averaged energy within $X=17$ for the reference configuration with $\theta_{\rm core}=2$, normalized to its initial enclosed energy. The two evolutions use the same prepared background and different grid spacings. The dotted line marks half-core depletion.}
    \label{fig:reference_energy}
\end{figure}

For $\theta_{\rm core}=2$, we measure the amplification of the unstable mode by projecting the difference between trajectories initialized with opposite perturbation signs onto the adjoint Floquet mode, as described in Supplemental Material Sec.~\ref{app:residual}. The common response to the background residual cancels at linear order. Over $25\leq\tau\leq75$, the fitted growth rates are $0.032234$ and $0.032207$ for $|\delta|=10^{-3}$ and $3\times10^{-4}$, respectively, compared with the outgoing Floquet prediction $\gamma=0.0322045$. Extending the fitting interval to $\tau=100$ gives $0.032300$ and $0.032213$, respectively. During the initial growth interval, the reference core energy remains approximately constant. Figure~\ref{fig:reference_energy} shows its subsequent evolution and its sensitivity to the spatial and temporal resolution.

Table~\ref{tab:events} gives the first crossings of the $50\%$ core depletion and $10\%$ outward energy transport thresholds for $\theta_{\rm core}=2$. We average the core energy and cumulative signed flux over a centered interval of length $2\pi/\omega$, normalize each quantity to the corresponding initial enclosed energy, and interpolate the first crossings linearly. Reducing $|\delta|$ from $10^{-3}$ to $3\times10^{-4}$ delays half-core depletion by $37.36$ and $37.46$ for positive and negative perturbations, respectively. The corresponding delays in outward energy transport are $37.55$ and $37.45$. Including the $10\%$ core depletion threshold, the measured delays agree with the Floquet prediction $\gamma^{-1}\ln(10/3)=37.39$ to within $0.8\%$ on both evolution grids. The outward energy flux is integrated at the Runge--Kutta stages, and the resulting outflow threshold times agree with those inferred from the enclosed energy loss to within $0.002$ for all resolved crossings in both benchmarks. The maximum relative energy imbalance, including absorption, remains below $1.8\times10^{-5}$.

\begin{table}[t]
    \caption{\label{tab:events}First energy threshold crossing times for $\theta_{\rm core}=2$, in units $\tau=m_at$, using an evolution grid spacing $h=0.05$. Half-core depletion is measured within the fixed radius $X=17.0$, relative to each trajectory's initial enclosed energy. The $10\%$ net outflow threshold is measured through $X=40$ and normalized to the corresponding initial energy $\mathcal E_{40}(0)$.}
    \begin{ruledtabular}
    \begin{tabular}{lcc}
    Preparation & $50\%$ core depletion & $10\%$ net outflow\\
    Reference ($\delta=0$) & 635.44 & 729.82\\
    $+10^{-3}$ & 205.37 & 194.94\\
    $+3\times10^{-4}$ & 242.73 & 232.48\\
    $-10^{-3}$ & 345.14 & 439.51\\
    $-3\times10^{-4}$ & 382.60 & 476.96
    \end{tabular}
    \end{ruledtabular}
\end{table}

We repeat the analysis for $\theta_{\rm core}=1$, obtaining $\omega=0.9988688$ and an outgoing Floquet growth rate $\gamma=0.0065264$. The quasibreather background includes odd harmonics through $n=7$ and is constructed within $X_{\rm b}=120$, with radial spacing $\Delta x=0.10$. The nonlinear evolution uses $X_{\rm box}=240$, with grid spacing $h=0.10$, time step $\Delta\tau=0.025$, and absorption beginning at $x=200$. The higher background harmonics and the perturbation tail are smoothly reduced to zero over $56<x<72$ and $58<x<70$, respectively. For perturbation amplitudes $|\delta|=10^{-3}$ and $3\times10^{-4}$, the $10\%$ core depletion times within $X=33.5$ are $826.7$ and $1011.8$ for positive perturbations and $1049.9$ and $1234.5$ for negative perturbations. The corresponding delays of $185.1$ and $184.6$ agree with the Floquet prediction of $184.5$. For positive perturbations, the $10\%$ net outflow threshold through $X=85$ is reached at $\tau=966.4$ and $1154.0$, giving a delay of $187.6$. Neither negative perturbation reaches this threshold by $\tau=1500$. At fixed diagnostic radii $X=33.5$ and $85$, halving the evolution grid spacing and time step to $h=0.05$ and $\Delta\tau=0.0125$ changes all resolved threshold times by less than $0.03$. Core depletion and outward energy transport through a finite radius thus need not occur on the same timescale.

Finally, we test the weak binding limit at $\theta_{\rm core}=0.1$ using the cubic Schr\"odinger approximation discussed in Sec.~\ref{app:modes}. We perform the evolutions using $\Delta\xi=0.05$ and $0.025$, with corresponding time steps $\Delta\zeta=0.002$ and $0.001$. The nonrelativistic stability analysis predicts a growth rate $\gamma\simeq6.26\times10^{-5}$, consistent with the independently calculated chiral Floquet result. Reducing the perturbation amplitude from $10^{-3}$ to $3\times10^{-4}$ predicts a delay $\Delta\tau\simeq1.92\times10^4$. Positive perturbations lead to focusing, while negative perturbations produce expansion. Measuring the time at which the peak field amplitude reaches twice its unperturbed central value in the focusing direction, and the time at which the core loses $10\%$ of its initial particle number in the expanding direction, we obtain delays in agreement with the analytical prediction to within $0.1\%$ on both numerical grids. These calculations confirm the logarithmic dependence of the nonlinear onset time in the weak binding approximation, without determining the subsequent relativistic evolution.

\section{Excitation of the unstable mode by the quasibreather residual}
\label{app:residual}

The quasibreather residual in Eq.~\eqref{eq:kg} acts as an inhomogeneous source in the linearized equation. To determine its projection onto the unstable radial direction, we use the discrete phase space vector $\mathbf Y=(x\theta,x\partial_\tau\theta)^{\rm T}$ and write $\mathbf y=\mathbf Y-\bar{\mathbf Y}$. The linearization of the numerical evolution gives
\begin{equation}
\frac{{\rm d}\mathbf y}{{\rm d}\tau}=\mathsf L(\tau)\mathbf y+\mathbf f(\tau),\qquad \mathbf f=\mathbf F_h(\bar{\mathbf Y})-\frac{{\rm d}\bar{\mathbf Y}}{{\rm d}\tau},
\label{eq:residual_forced}
\end{equation}
where $\mathbf F_h$ is the spatially discretized evolution operator, including the absorbing region, and $\mathsf L=\partial\mathbf F_h/\partial\mathbf Y$ evaluated on the prepared periodic background. In the continuum and away from the absorber, $\mathbf f=(0,-x\mathcal R)^{\rm T}$, with $\mathcal R=\partial_\tau^2\bar\theta-\nabla_x^2\bar\theta+U'(\bar\theta)$. The numerical residual also includes the effects of interpolation, smoothing, and finite domain preparation. Let $T=2\pi/\omega$ and let $\mathsf M$ denote the homogeneous discrete monodromy operator over one period. Its unstable right and left eigenvectors satisfy
\begin{equation}
    \mathsf M\mathbf r = \mu\mathbf r,\qquad \mathsf M^{\rm T} \boldsymbol\ell = \mu\boldsymbol\ell,\qquad \mu=e^{\gamma T} > 1\,.
    \label{eq:residual_adjoint}
\end{equation}
We construct the transpose of the discrete fourth-order Runge--Kutta propagator and determine its unstable left eigenvector by power iteration. We normalize $\boldsymbol\ell$ by $\boldsymbol\ell^{\rm T}\mathbf q=1$, where $\mathbf q$ is the initial perturbation vector in the normalization adopted for the corresponding preparation. The projected amplitude $A_j=\boldsymbol\ell^{\rm T}[\mathbf Y(jT)-\bar{\mathbf Y}(0)]$ is then in the same signed units as $\delta$. Within the linear evolution on the prescribed periodic background,
\begin{equation}
    A_{j+1}=\mu A_j+B,\qquad B=\boldsymbol\ell^{\rm T}\mathbf b,
    \label{eq:residual_recurrence}
\end{equation}
where $\mathbf b$ is the response at $\tau=T$ obtained by integrating Eq.~\eqref{eq:residual_forced} with vanishing initial deviation. For $A_0=\delta$, the solution is
\begin{equation}
    A_j=(\delta+\delta_{\rm eff})\mu^j-\delta_{\rm eff},\qquad \delta_{\rm eff}\equiv\frac{B}{\mu-1}\,.
    \label{eq:effective_seed}
\end{equation}
The exponential contribution is controlled by $\delta+\delta_{\rm eff}$, not by the rms magnitude of the Klein--Gordon residual. When this term dominates and the trajectories depart along the same unstable direction, the time to a fixed threshold is expected to scale as $\tau_{\rm dep}\simeq A_\pm+\gamma^{-1}\ln(1/|\delta+\delta_{\rm eff}|)$, with the constant depending on the sign and threshold. This expression assumes that the periodic background remains a valid description of the initial growth and does not predict the nonlinear evolution after departure.

To examine the dependence of the effective seed on the numerical preparation, we consider a separate sequence of backgrounds at $\theta_{\rm core}=2$, constructed using a second-order radial discretization, odd harmonics through $n=7$, and the outer boundary condition $c_1(X_{\rm b})=0$. For $X_{\rm b}=40$ and background spacing $h_{\rm b}=0.05$, we evolve the field on $X_{\rm box}=80$ with spacing $h=0.10$. The discrete monodromy calculation gives $\gamma\simeq0.03214631$, consistent with the outgoing Floquet value for the same background. The contributions to $\delta_{\rm eff}$ from the intervals $0<x\leq16$ and $37<x\leq43$ are $-2.19\times10^{-5}$ and $+1.52\times10^{-5}$, respectively, resulting in a net effective seed $\delta_{\rm eff}\simeq-6.85\times10^{-6}$. The projection of the nonlinear reference trajectory has changed sign by $\tau\simeq240$, indicating a departure from the fixed-background prediction. Halving the background spacing at fixed evolution resolution changes the effective seed to $+9.57\times10^{-6}$ and the half-core depletion time from $405.0$ to $325.4$. The change in sign of the projected seed and the deviation from the linear prediction prevent a direct comparison of these depletion times using a common onset constant.

To isolate the effect of background discretization, we fix the construction radius at $X_{\rm b}=60$ and evolve the field on $X_{\rm box}=100$, with absorption beginning at $x=80$. The smooth radial cutoff of the higher harmonics remains fixed over $16<x<26$. We vary the background spacing $h_{\rm b}$ while keeping the evolution spacing fixed at $h=0.10$. The time step is chosen to sample integer background periods, $\Delta\tau=T/\lceil4T/h\rceil$. Throughout this comparison, we retain the perturbation mode and normalization of the second-order background constructed at $X_{\rm b}=40$ and $h_{\rm b}=0.05$, together with its initial core radius $X_{90}\simeq16.53$, rounded to the evolution grid radius $X=16.5$. Energies are normalized to the initial enclosed energy, and the first crossings of the $10\%$ and $50\%$ depletion thresholds are interpolated between consecutive period samples. These stroboscopic depletion times differ in definition from the cycle-averaged times in Table~\ref{tab:events}.

\begin{table}[t]
    \centering
    \caption{Adjoint Floquet seed and nonlinear reference depletion times at $\theta_{\rm core}=2$ for second-order backgrounds constructed on $X_{\rm b}=60$ with $c_1(X_{\rm b})=0$ and evolved on $X_{\rm box}=100$. The evolution grid spacing is held fixed. The last two columns give the first crossing times for the loss of $10\%$ and $50\%$ of the initial core energy.}
    \label{tab:residual_refinement}
    \begin{ruledtabular}
    \begin{tabular}{cccccc}
    $h_{\rm b}$ & $h$ & $\gamma$ & $10^6\delta_{\rm eff}$ & $\tau_{10\%}$ & $\tau_{50\%}$ \\
    0.1000 & 0.10 & 0.03214727 & $-87.760$ & 301.84 & 416.04 \\
    0.0500 & 0.10 & 0.03218938 & $-21.999$ & 344.58 & 458.50 \\
    0.0250 & 0.10 & 0.03219995 & $-5.549$ & 387.38 & 501.01 \\
    0.0125 & 0.10 & 0.03220260 & $-1.436$ & 429.64 & 543.04 \\
    \end{tabular}
    \end{ruledtabular}
\end{table}

The magnitude of the effective seed decreases approximately fourfold with each halving of the background grid spacing, consistent with the leading discretization error of the second-order background solver. Using the outgoing Floquet growth rate $\gamma=0.0322045$ as a common estimate, Eq.~\eqref{eq:effective_seed} predicts successive delays
\begin{equation}
    \Delta\tau_{\rm pred}=\frac{1}{\gamma}\ln\left|\frac{\delta_{\rm eff}(h_{\rm b})}{\delta_{\rm eff}(h_{\rm b}/2)}\right|.
    \label{eq:residual_delay}
\end{equation}
The predicted delays of $43.0$, $42.8$, and $42.0$ agree with the measured half-core depletion delays of $42.5$, $42.5$, and $42.0$, respectively. At fixed background spacing $h_{\rm b}=0.05$, varying the evolution spacing from $h=0.20$ to $0.05$ changes the magnitude of the effective seed by approximately $3\%$. These results support the logarithmic dependence of the departure time on the unstable-mode amplitude generated by background discretization errors.

For the fourth-order background with an exponentially decaying fundamental, we fix $h_{\rm b}=0.05$ and use the core radius $X=17$. The adjoint calculations and corresponding period-aligned nonlinear evolutions are performed on $X_{\rm box}=100$, with absorption beginning at $x=80$. Decreasing the evolution spacing from $h=0.10$ to $0.05$ changes $\delta_{\rm eff}$ from $-4.5\times10^{-8}$ to $-8.7\times10^{-8}$. To identify the spatial origin of the effective seed, we restrict the forcing term in Eq.~\eqref{eq:residual_forced} to successive radial intervals and evaluate their contributions separately. For $h_{\rm b}=h=0.05$, the region $16<x\leq26$, where the higher background harmonics are smoothly suppressed, contributes $-8.41\times10^{-8}$ to the total effective seed $\delta_{\rm eff}\simeq-8.72\times10^{-8}$. Approximately $97\%$ of the net effective seed originates in the cutoff region. The contribution from the inner core $0<x\leq16$ is only $-5.8\times10^{-10}$. Moving the cutoff to $30<x<50$ gives effective seeds of $+4.1\times10^{-8}$ and $-6.2\times10^{-10}$ on the same grids. These variations reflect the competing contributions to the excitation of the unstable mode. The forced response does not explicitly include the time integration error of the background. At $h=0.10$, approximately halving the time step brings the effective seed inferred from the first period of the nonlinear evolution from $-4.86\times10^{-8}$ to $-4.53\times10^{-8}$, closer to the prediction $-4.51\times10^{-8}$. The effective seed contains contributions from the imperfect periodicity of the quasibreather, the finite-energy preparation, and the numerical discretization. The present analysis does not isolate a continuum residual or determine an intrinsic lifetime for an unperturbed quasibreather. For the fourth-order background, the effective seeds obtained from the spatially discretized residual predict a shift in the half-core depletion time of $20.4$, compared with the measured shift of $18.3$. Using instead the effective seeds inferred from the projection of the first period of the nonlinear evolutions gives a predicted shift of $18.2$. The latter estimate also accounts for the time integration error of the background, which becomes relevant when the projected spatial residual is small.

\end{document}